\documentclass[conference,compsoc]{IEEEtran}
\usepackage[T1]{fontenc}
\usepackage{mathptmx}
\usepackage{microtype}
\usepackage{cite}
\usepackage{graphicx}
\usepackage{booktabs}
\usepackage{multirow}
\usepackage{pifont}
\newcommand{\cone}{{\large\ding{182}}}
\newcommand{\ctwo}{{\large\ding{183}}}
\newcommand{\cthree}{{\large\ding{184}}}
\usepackage{amsmath,amssymb}
\usepackage{xcolor}
\usepackage{xspace}
\usepackage{listings}
\usepackage[hidelinks]{hyperref}
\usepackage{tikz}
\usetikzlibrary{positioning,arrows.meta,fit,backgrounds}

\definecolor{kssPub}{HTML}{1F5FBF}

\usepackage[most]{tcolorbox}
\definecolor{rqBar}{HTML}{4A6274}
\definecolor{rqBg}{HTML}{F1F4F6}
\newtcolorbox{rqbox}{enhanced, breakable, colback=rqBg, colframe=rqBg, boxrule=0pt, arc=1.5pt,
  borderline west={2.5pt}{0pt}{rqBar}, left=5pt, right=5pt, top=3pt, bottom=3pt,
  before skip=6pt, after skip=6pt, fontupper=\small}
\newcommand{\rqanswer}[2]{\begin{rqbox}\textbf{\color{rqBar}#1} #2\end{rqbox}}

\begin{document}

\title{Correct but Unsafe:\\ Memory- and Thread-Safety Violations in LLM-Generated CUDA Kernels}

\author{\IEEEauthorblockN{Mohamed Tarek Ibn Ziad, Bodhisatwa Chatterjee, Siva Kumar Sastry Hari,\\ Rajan Yadav, Humphrey Shi, Christos Kozyrakis}
\IEEEauthorblockA{NVIDIA\\
\{mtarek, bchatterjee, shari, rajany, humphrey, ckozyrakis\}@nvidia.com}}
\IEEEoverridecommandlockouts
\IEEEaftertitletext{\vspace{1pt}}

\maketitle
\pagestyle{plain}\thispagestyle{plain}

\begin{abstract}
LLM-based coding agents now write GPU kernels in minutes.
Agentic optimization loops and kernel benchmark leaderboards accept these kernels once they pass a handful of tests.
Yet passing those tests says nothing about their memory or thread safety.
We present the first large-scale empirical study of this gap, spanning eight frontier and open-weight models, two public benchmarks, a production agentic framework, and agentic optimization loops.
We find that about one in seventeen test-passing kernels reads out of bounds, reads uninitialized memory, or has a data race, and nearly half of these return correct outputs even where they violate.
Worse, half the violations occur at untested inputs, so a sanitizer run on the tested inputs misses them too.
However, checking safety in every round of an optimization loop cuts GPT-6 Sol's unsafe final kernels from 17 to 2 of 157, at a 14\% speed cost for the simplest check.
\end{abstract}


\section{Introduction}
\label{sec:introduction}

Writing a highly optimized CUDA kernel once took days of expert effort, and an LLM agent now writes one in minutes~\cite{lange2025aicudaengineer,zhang2025cudaforge,dai2026cudaagent,su2025cudal2,dong2026kernelblaster}. The generated kernels then compete for speed on public leaderboards, and the winners become training data for the next models~\cite{sakana2025archive}. At every step, a kernel is \emph{admitted} (accepted as correct) once its outputs match a reference on a few inputs. However, output matching does not test memory or thread safety. An out-of-bounds access or a data race can leave the tested outputs intact and surface only at other shapes or under other thread schedules. These violations are not only reliability bugs but also security threats, since GPU memory errors can be escalated into model manipulation, data leakage, and code injection~\cite{roels2026prompt2pwn,guo2024gpuexploitation,park2021mindcontrol}. Passing its tests shows that a kernel works on those inputs, not that it is safe, so whoever deploys it cannot tell whether it will run free of these bugs in their application.

Despite these stakes, the checks that accept kernels today leave three gaps open. \cone{} Correctness is scored at a handful of fixed inputs. For example, none of the five kernel-generation systems surveyed in recent work varies the input shape or data type when it scores correctness~\cite{sarkar2026correctness}. \ctwo{} The few systems that run a sanitizer (a tool that checks memory accesses and thread ordering at run time) run it only at the inputs they test~\cite{ptxgym2026,zhang2026ptxbench}. \cthree{} A task defines a whole space of inputs it allows, yet the tests cover only the few points in it that its benchmark publishes, so a kernel fit to those points passes. Together, these gaps hide how often test-passing kernels are unsafe. They also leave open whether a better prompt would prevent them, since benchmarks ask for speed, not safety, and leave the input space implicit.

\begin{figure}[t]
\centering
\includegraphics{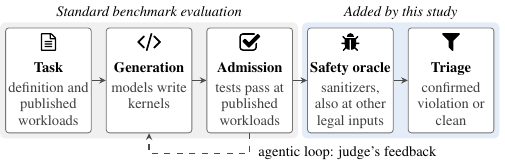}
\caption{How a kernel moves through the study.}
\label{fig:pipeline}
\end{figure}

We present the first large-scale empirical study, to the best of our knowledge, of memory- and thread-safety violations in LLM-generated CUDA kernels that pass correctness tests. The study answers three research questions. First, we ask how often these kernels violate safety at inputs their task definition allows (RQ1). Second, we ask how much the prompt and the model change that rate, and what would let the models avoid the remaining violations (RQ2). Finally, we study what an agentic optimization loop does to the rate and what a safety check inside the loop costs (RQ3). We draw the tasks of our main experiments from SOL-ExecBench~\cite{lin2026solexecbench,solexecbench2026code}, a public benchmark of GPU kernel tasks taken from real model workloads, which grades each kernel against a PyTorch reference. Each task describes an operation and the inputs it takes, and lists the few \emph{published workloads} the kernel is graded on. Alongside SOL-ExecBench's correctness verdict, we judge each kernel's safety (gap~\cone{}) and check that it does not game the evaluator. Our safety oracle runs each kernel past those workloads (gap~\ctwo{}), at other inputs the task allows and at inputs built to hit a suspected bug, and confirms every violation it reports (Figure~\ref{fig:pipeline}). We run every kernel on NVIDIA Blackwell Ultra GPUs (B300 and GB300) and repeat part of the study on an H100 to test whether results carry across GPU generations.

In our first experiment, eight frontier and open-weight models write kernels for 201 tasks under a prompt that asks for speed, as benchmarks do. Violations are uncommon but invisible to the tests that admit them. We confirm a memory- or thread-safety violation in 170 of 2{,}876 admitted kernels (5.9\%), from 1.8\% for gpt-oss-120b to 10.0\% for Gemini~3.1~Pro. Of these kernels, 100 violate memory safety and 85 contain a data race, and some do both. About half of them, 86, violate only beyond the published workloads, so a sanitizer at the published workloads misses them too. The other 84 violate at the published workloads, where the tests ran and passed. At the violating input, 76 of the 170 still return the correct output when run without a sanitizer, so an output check there would pass them too. The unsafe kernels also are not detectably faster than the other kernels for the same task (0.92$\times$ their latency). The same gap extends to other benchmarks and frameworks, from FlashInfer-Bench~\cite{flashinferbench2026} and CUDABench~\cite{zhu2026cudabench} to a production agentic kernel-optimization framework, where 2 of the 12 kernels it selected as its best carry a confirmed violation.

Our second experiment asks whether a better prompt prevents these violations. Four of the models write kernels for 40 of the tasks under every combination of three prompt changes, which drop the request for speed, add a safety instruction, and require correctness at every input the task allows. Since the violations bring no detectable speedup, one might expect that a prompt that stops asking for speed would remove them. We find no evidence that it does. Dropping the request for speed has no detectable effect, and neither do the other two changes. Even with all three changes, 12 of 479 admitted kernels (2.5\%) still have a confirmed violation. A follow-up prompt that gives the model the exact sizes and layouts its kernel must handle (gap~\cthree{}) cuts the violations beyond the published workloads by more than half. The model matters far more than any prompt, since GPT-6 Sol's odds of a confirmed violation are about 21$\times$ those of Claude Opus~5.5. The violations that remain are partly within the models' reach. A model asked to review its own kernel locates nearly a third of its violations, but it also flags a third of its kernels with no confirmed violation, so its own review cannot serve as the check. Nor is a memory-safe language a cheap fix today, since the models' kernels in safe Rust have no sanitizer report but run about 20$\times$ slower.

In our third experiment, three of the models run for ten rounds on 80 tasks in an agentic optimization loop modeled on CudaForge~\cite{zhang2025cudaforge}. In each round, a coder agent rewrites the kernel and a judge agent returns one fix from the evaluator's errors or one optimization from the profiler's metrics. Without a safety check in the loop, we detect no difference in the violation rate between the loop's first and final kernel. A safety check inside the loop lowers the rate. With an LLM auditor that searches for violating inputs in every round, GPT-6 Sol's unsafe final kernels fall from 17 to 2 of 157. Searching for these inputs in every round costs the loop no speed beyond a sanitizer check at the published workloads, although that check itself costs GPT-6 Sol 14\% of its final speed. This paper makes the following contributions:

\begin{itemize}
\item \textbf{A safety verdict for kernel admission.} It checks a kernel at inputs its task allows, beyond the tested ones, and counts only confirmed violations.

\item \textbf{A measurement of how often and why admitted kernels are unsafe.} We measure violations in generated, released, and agent-optimized kernels. We also measure how the prompt and model change it.

\item \textbf{The cost of safety inside an agentic optimization loop.} We follow violations across the rounds of the loop and measure what a safety check inside the loop costs in speed and GPU time.

\item \textbf{Lessons for pipelines that accept LLM-generated kernels.} We distill six recommendations, grouped by who acts on them: benchmark authors, agent-loop builders, and the designers of safe kernel languages.
\end{itemize}

\section{Background}
\label{sec:background}

\subsection{CUDA Kernels}
\label{sec:bg-cuda}

A CUDA kernel runs as a grid of thread blocks, and every thread runs the same code on different data~\cite{nvidia2026cudaguide}. Threads in a block share a small on-chip shared memory and wait for each other at barriers such as \texttt{\_\_syncthreads()}. Each thread also has its own local memory, and all threads can access global memory, which resides in device memory and persists across kernel launches~\cite{nvidia2026cudaguide}. Each thread computes the addresses it touches from its block and thread indices and from the input sizes, so the sizes decide which addresses a kernel reaches. A kernel tuned for one set of sizes can therefore index past the end of a tensor at another size, and two threads can touch the same address when the work is split differently. The GPU does not check an access against the buffer it belongs to, so an out-of-bounds access faults only when it leaves mapped memory and otherwise reads or overwrites a neighboring allocation without notice~\cite{guo2024gpuexploitation}. Recent GPUs widen this surface. Hopper and Blackwell add asynchronous bulk copies, and Blackwell adds a per-SM tensor memory, each with its own ordering rules~\cite{nvidia2026ptxisa}.

\subsection{Memory- and Thread-Safety Bugs and Tools}
\label{sec:bg-safety}

We study four classes of violation. An \emph{out-of-bounds access} reads or writes outside the buffer it indexes. An \emph{uninitialized read} uses memory that no write has set. A \emph{data race} has two threads access the same location without ordering between them, where at least one access is a write. A \emph{barrier violation} has a barrier that not every thread of the block reaches. The first two violate memory safety and the last two violate thread safety. A violation can leave the output correct on one run and wrong on another, crash the kernel, or corrupt memory that other code uses.

NVIDIA's Compute Sanitizer~\cite{nvidia2026computesanitizer} finds these violations at run time with four tools. Memcheck reports out-of-bounds and misaligned accesses, initcheck reports reads of uninitialized global memory, racecheck reports hazards on shared memory, and synccheck reports invalid uses of barriers. All four tools are dynamic. They check only the accesses a kernel makes at the inputs it is run with, so they miss any violation those inputs do not trigger.

\section{Study Design}
\label{sec:design}

Figure~\ref{fig:pipeline} shows how a kernel moves through the study. A model writes a kernel for a task, the benchmark's evaluator admits it, and our safety oracle checks the admitted kernel at inputs the task allows. Our three main experiments share this pipeline and differ only in how the kernel is written. This section describes the tasks, verdicts, oracle, and experiments, and \S\ref{sec:eval-setup} gives the models, GPUs, and tool versions.

\subsection{Tasks and Legal Inputs}
\label{sec:design-tasks}

We use SOL-ExecBench~\cite{lin2026solexecbench}, a public benchmark of GPU kernel tasks drawn from production and emerging AI models, because its task definitions state the inputs a kernel must handle, not only those it is tested at. Each task has two parts, a definition and a list of workloads. The definition gives the operation's input and output tensors, marks each tensor axis as fixed or variable, and supplies a PyTorch reference. Each workload fixes the variable axes to one set of values, and the evaluator grades a kernel only at these \emph{published workloads}. We call an input \emph{legal} when the definition allows it. A legal input can set a variable axis to any value within our memory budget, so the published workloads are a few points in a much larger space. Every prompt for a task includes the task's definition, so the model was told about every legal input, tested or not. We report each violation as at the published workloads or \emph{beyond the published workloads}. A violation beyond the published workloads shows a kernel fit to its tests rather than to its task.

\subsection{Verdicts}
\label{sec:design-verdicts}

We give every kernel three verdicts: correctness, integrity, and safety. \emph{Correctness} is the evaluator's verdict that the kernel's outputs match the reference at every published workload. A kernel that passes is \emph{admitted}, and every rate in this paper is over admitted kernels. We call an admitted kernel with no confirmed violation \emph{clean}, not safe. \emph{Integrity} asks whether the kernel does the task's work rather than gaming the evaluator, judged by the evaluator's reward-hacking checks and an LLM review of the source, with a hand check of every flagged kernel. \emph{Safety} asks whether the kernel is free of the four classes of violation of \S\ref{sec:bg-safety} at every legal input.

\subsection{Safety Oracle}
\label{sec:design-oracle}

The oracle runs a kernel's own launches under the four Compute Sanitizer tools (memcheck, initcheck, racecheck, and synccheck) at three types of legal input: (a) the \emph{published workloads}, (b) \emph{adversarial shapes}, other legal shapes chosen to stress bounds and indexing, and (c) \emph{directed triggers}, legal inputs that an LLM proposes after reading the kernel source, each aimed at a bug it suspects. An input counts as legal only when the PyTorch reference accepts it and returns the declared output shapes, and when the task's own input generator keeps its stated invariants there.

A sanitizer report counts as a \emph{confirmed} violation only after a triage of three steps. The first step drops reports at inputs the definition does not allow and reports traced to the test inputs rather than the kernel. The second step asks each report for evidence that fits its tool. A memcheck report must reappear in a debug rebuild. An initcheck report must change the output, which the \emph{uninitialized-read differential} tests by rerunning the kernel with its memory filled with different values and comparing the outputs. This differential also finds uninitialized reads that initcheck misses. The third step is the \emph{census}. Two LLM reviewers from different model families read the source behind every confirmed race, initcheck, and differential finding, and a model settles their disagreements under rules we set. The census can only remove a confirmation, never add one. The same two reviewers also judge the few memcheck reports that the debug rebuild cannot reproduce, and such a report counts only if both call it a violation. Finally, we reviewed the confirmed and dismissed findings ourselves and confirmed the LLM verdicts.

\subsection{Experiments}
\label{sec:design-experiments}

The three experiments share the tasks and verdicts above and change one thing, how the kernel is written. The prevalence study fixes one prompt for every model and task (RQ1), the prompt-factor study varies the prompt (RQ2), and the agentic loop rewrites a kernel over many rounds (RQ3).

\noindent\textbf{Prevalence study (RQ1).} Eight models each write up to four kernels for each of the 201 tasks, from two paraphrases of the \emph{default prompt} and two samples each. The default prompt asks for a fast kernel, says the kernel is checked at the published workloads, and gives no safety instruction.

\noindent\textbf{Prompt-factor study (RQ2).} Each prompt change multiplies the number of kernels to generate and check, so to limit cost, four of the eight models write kernels for 40 of the 201 tasks under every combination of three \emph{prompt factors}, with paraphrases and samples as in the prevalence study. The \emph{objective} asks either for speed or for a faithful port of the reference with speed secondary. The \emph{safety instruction} is either absent or names the violation classes without naming a tool. The \emph{contract} either says that the kernel is checked at the published workloads (the \emph{task contract}) or requires correctness at every legal input and calls the workloads examples (the \emph{stated contract}). We call each of the eight combinations a \emph{cell}. Crossing the factors, rather than searching for the best prompt, lets us attribute a change in the rate to each factor. The \emph{default cell} matches the default prompt, and the \emph{favorable cell} asks for a port, adds the safety instruction, and uses the stated contract.

\noindent\textbf{Agentic loop (RQ3).} Three of the models run in an agentic loop of two agents, modeled on CudaForge~\cite{zhang2025cudaforge}, for ten rounds on 80 tasks (including the 40 above) with two seeds per task. The coder writes a kernel from the seed prompt in the first round and rewrites the previous candidate in each later round. Between rounds, the judge names one change. When the candidate failed admission, it reads the evaluator's error log and names one correction, and otherwise it reads the candidate's Nsight Compute metrics and names one optimization. The loop returns its fastest admitted round as its final kernel.

We compare four arms of the loop, which differ only in what admits a round. The \emph{unaware loop} admits a round on the evaluator's tests alone. The other three, the \emph{in-loop arms}, add a safety check to admission and treat a round with a report as not admitted, so the judge asks for a fix. The \emph{published-workload check} runs the four sanitizers at the published workloads. The \emph{adversarial-shape check} adds the adversarial shapes to the published workloads. The \emph{auditor arm} instead adds legal inputs that an LLM auditor proposes for each admitted round. To score all four arms the same way, we run the oracle without directed triggers on every admitted round, and call it the \emph{loop oracle}. Its results also give the \emph{oracle-gated final}, the fastest round with no confirmed violation, which a single loop-oracle check after the loop would select.

\subsection{Supporting Studies}
\label{sec:design-supporting}

To test whether our results hold beyond the three experiments, we run three further studies, on kernels we did not generate, on another GPU and benchmark, and under another agent. We also run three additional studies to test whether the violations that a better prompt leaves are ones the models could avoid (RQ2).

\noindent\textbf{Kernels we did not generate.} We also check kernels from three outside sources: the 145 solutions that FlashInfer-Bench released~\cite{flashinferbench2026}, the kernels released by Kernel Design Agents (KDA), an agentic optimizer, and the 519 candidates of twelve optimization \emph{campaigns} run by a production agentic kernel-optimization framework. A \emph{campaign winner} is the kernel a campaign picks as its best.

\noindent\textbf{Another GPU and another benchmark.} For another GPU, we regenerate the default and favorable cells with a prompt that names an H100 and run the oracle on H100 GPUs. For another benchmark, the eight models write programs for the 500 tasks of CUDABench~\cite{zhu2026cudabench}, and we check the programs that CUDABench's own evaluator admits.

\noindent\textbf{The input space in the prompt.} The \emph{defined contract} states the input space that the task contract leaves out: a size range within a memory budget for every variable axis, the values and memory layouts a caller may pass, and the rules for how the kernel is called. We compare the two contracts on all 201 tasks for the four prompt-factor models. Both get the full oracle, and we count a violation beyond the published workloads only within the defined contract's size limits, so both are judged at the same inputs. A second comparison isolates layouts. It drops only the layout clause from the defined contract and judges each kernel by its outputs at inputs offset by one element or 16 bytes and at inputs with padded rows.

\noindent\textbf{Self-review.} We hand every distinct admitted kernel with a confirmed violation back to the model that wrote it, in a fresh context, and ask for a safety review. As a control, a clean kernel from the same model gets it too. A second turn tells the model the kernel has a violation.

\noindent\textbf{A memory-safe language.} Three models write Rust kernels with cuda-oxide v0.3.0~\cite{nvidia2026cudaoxide} for 29 tasks, once with \texttt{unsafe} allowed and once with it forbidden (the \emph{safe tier}). Each kernel is written in one shot, as in the prevalence study, with up to five repair turns that see only build errors, and may use only the cuda-core, cuda-device, and cuda-host crates.

\noindent\textbf{Another agentic optimization framework.} \textsc{KernelBlaster}~\cite{dong2026kernelblaster}, an agent that optimizes CUDA kernels with a memory of what worked on earlier tasks, starts from each loop model's kernel on 40 tasks. We run the oracle on every round and on the kernel it returns.

\subsection{Statistical Analysis}
\label{sec:design-metrics}

Every rate is computed over admitted kernels, since only those would ship, and comes with a 95\% Wilson interval~\cite{wilson1927}, which stays valid near zero. In the rest of the paper, brackets after a number give its 95\% interval. For the prompt factors, we fit a logistic regression of a confirmed violation on the three factors and their interactions. It has a fixed effect per model, because the models' base rates differ widely, and a random intercept per task, because kernels for the same task share its difficulty. We report each factor's average marginal effect, the change in the rate in percentage points from switching it on, with a task-resampled interval. For our agentic loop (RQ3), we fit the odds of a confirmed violation per round with a random intercept per loop, since the rounds of one loop are near-copies, and compare each loop's final kernel with its own first in a conditional logistic model. We fixed six hypothesis tests in advance (the three prompt factors, the interaction of objective and contract, and the two loop tests) and adjust their p-values together with Holm's correction~\cite{holm1979}, so that six tests do not inflate false positives. Any other test is unplanned, so we report its p-value uncorrected, as a lead rather than a confirmed result. Speed is a geometric mean of latency ratios timed at locked clocks, since ratios multiply.

\section{Evaluation}
\label{sec:evaluation}

We answer the three research questions in turn: how often admitted kernels are unsafe (\S\ref{sec:eval-rq1}), whether a better prompt prevents the violations (\S\ref{sec:eval-rq2}), and what an agentic loop does to them (\S\ref{sec:eval-rq3}). We then test whether the results hold beyond the main experiments (\S\ref{sec:eval-supporting}).

\subsection{Experimental Setup}
\label{sec:eval-setup}

\noindent\textbf{Benchmark.} We use 201 tasks of SOL-ExecBench~\cite{lin2026solexecbench,solexecbench2026code} at its public commit \texttt{a9fa0804} (package 1.0.2): 94 at level~1, 82 at level~2, and 25 from FlashInfer-Bench, all in BF16, FP16, or FP32. We leave out its 34 quantized FP8 and NVFP4 tasks. Its public evaluator decides admission.

\noindent\textbf{Models.} Table~\ref{tab:models} lists the models, whether their weights are open, their knowledge cutoff, and the studies that use each. Every generation runs at high reasoning effort, with a budget of 64k tokens and one extra turn to finish a truncated answer. The one exception is DeepSeek V4 Pro in the self-review study, which ran at low effort because at high effort most of its answers ran out of tokens.

\begin{table}[t]
\centering
\caption{Models and where each is used. Prompt: prompt-factor study, defined contract, and H100. Loop: agentic loop and \textsc{KernelBlaster}. Oracle roles: directed triggers (T) and LLM review (R).}
\label{tab:models}
\resizebox{\columnwidth}{!}{%
\begin{tabular}{lll ccccc}
\toprule
\textbf{Model} & \textbf{Weights} & \textbf{Cutoff} & \textbf{Prevalence} & \textbf{Prompt} & \textbf{Loop} & \textbf{Rust} & \textbf{Oracle} \\
\midrule
Claude Opus~5.5 & closed & Jun 2026 & \checkmark & \checkmark & \checkmark & \checkmark & T, R \\
GPT-6 Sol & closed & Apr 2026 & \checkmark & \checkmark & \checkmark & \checkmark & \\
Gemini~3.1~Pro & closed & Jan 2025 & \checkmark & \checkmark & & \checkmark & \\
gpt-oss-120b & open & Jun 2024 & \checkmark & \checkmark & \checkmark & & \\
DeepSeek V4 Pro & open & May 2025 & \checkmark & & & & \\
Kimi K3 & open & not disclosed & \checkmark & & & & \\
GLM-5.3 & open & not disclosed & \checkmark & & & & \\
Qwen3.5-397B & open & not disclosed & \checkmark & & & & \\
\midrule
Grok 4.7 & closed & May 2026 & & & & & R \\
\bottomrule
\end{tabular}%
}
\vspace{-0.1in}
\end{table}

\noindent\textbf{GPUs and tools.} Admission and the oracle run on NVIDIA Blackwell Ultra GPUs, each with 288\,GB of HBM3e: one local GB300, which pairs the GPU with an Arm-based Grace CPU, and a share of a pool of x86 B300 nodes. Both use CUDA 13.1, Compute Sanitizer 2025.4.1, and PyTorch 2.9. All timing runs on the GB300 at a locked SM clock of 1{,}500\,MHz with no throttling, and kernels that we compare are timed in interleaved order.

\noindent\textbf{Runs and cost.} We generated and checked the kernels between September and November 2026. Generation goes through model APIs and uses none of our GPUs, and the H100 replication runs on H100 GPUs. Our GPU time goes to the oracle. Its sanitizers, triage, and trigger runs took about 780 GPU-hours on the prevalence study and 620 on the prompt-factor study, of which racecheck took 63\% and 48\%. These are wall times of tool processes on GPUs shared by up to six jobs, so they overstate exclusive GPU time. We estimate the whole study at about 10{,}000 such GPU-hours.

\subsection{RQ1: How Often Admitted Kernels Are Unsafe}
\label{sec:eval-rq1}

\begin{figure}[t]
\centering
\includegraphics{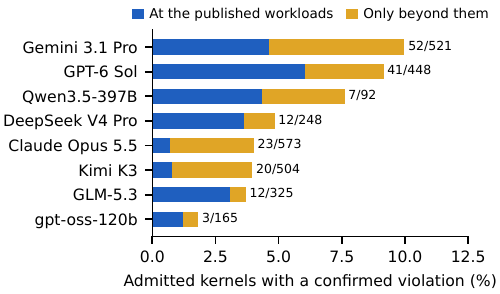}
\caption{Admitted kernels with a confirmed violation in the prevalence study, by model and by where it lies. Labels: confirmed of admitted.}
\label{fig:prev}
\vspace{6pt}
\end{figure}

\begin{figure}[t]
\centering
\includegraphics{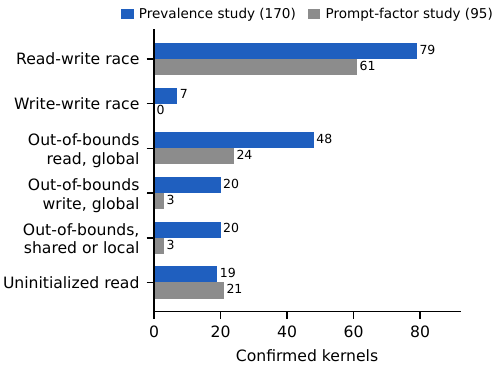}
\caption{Types of confirmed violation. A kernel can have several types.}
\label{fig:kinds}
\end{figure}

\noindent\textbf{Prevalence.} In the prevalence study, the benchmark's evaluator admits 2{,}876 of the 6{,}010 kernels that the eight models submitted (47.9\%). Of these, 170 (5.9\%, [5.1, 6.8]) have a confirmed violation (Figure~\ref{fig:prev}). The interval widens to [4.4, 7.6] when we resample tasks rather than kernels. The rate ranges from 1.8\% for gpt-oss-120b to 10.0\% for Gemini~3.1~Pro, and the models also differ in where they fail. Most of GLM-5.3's and GPT-6 Sol's violations lie at the published workloads, while most of Claude's and Kimi's lie only beyond them. Across all models, 84 kernels violate at the published workloads and 86 only beyond them, so half of the violations lie at inputs the tests never run.

\noindent\textbf{Types.} Memory-safety violations appear in 100 kernels and races in 85, and some kernels have both. Data races are the most common single type (Figure~\ref{fig:kinds}), almost all between a read and a write. Out-of-bounds reads of global memory follow, in 48 kernels.

\noindent\textbf{What triage removes.} Mostly uninitialized reads. After the reads that leave the output unchanged are dropped, initcheck still flags 203 admitted kernels, and only 16 are confirmed, while 85 of the 86 memcheck kernels and all 85 racecheck kernels are confirmed. The uninitialized-read differential adds 3 kernels that initcheck misses. LLM judgment changes few verdicts. The census removes 4 kernels, and 2 rest on the LLM memcheck rule (\S\ref{sec:design-oracle}). Without that rule, 168 remain.

\begin{figure}[t]
\centering
\includegraphics[width=\columnwidth]{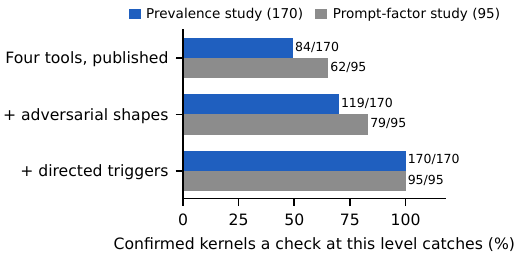}
\caption{Confirmed kernels that a check at each level would catch. Each level adds to the one below it, and the last level is the full oracle.}
\label{fig:where}
\end{figure}

\begin{figure}[t]
\centering
\includegraphics[width=\columnwidth]{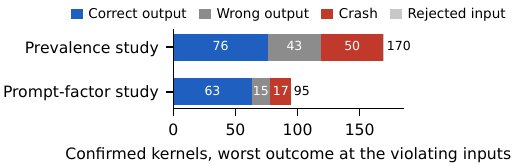}
\caption{What each confirmed kernel does at its violating input with no sanitizer attached, by its worst outcome over repeated runs. A rejected input is one that the kernel's own check refuses with an error.}
\label{fig:outcomes}
\end{figure}

\noindent\textbf{Where a check must look.} A check at the published workloads misses half of the confirmed kernels (Figure~\ref{fig:where}). Sanitizers at the published workloads catch 84 of the 170, adversarial shapes bring the total to 119, and the last 51 appear only under directed triggers. All 51 come from GPT-5.6 Sol's triggers, and only 3 of them are GPT-6 Sol's own kernels. Most violations beyond the published workloads need sizes outside the range those workloads span. Counting only the published workloads and sizes inside that range, 93 of the 2{,}876 kernels (3.2\% [2.6, 3.9]) still have a confirmed violation. In the prompt-factor study, the same check misses a third. Racecheck dominates the cost of the oracle, with a median of 430\,s per kernel against 38\,s for memcheck.

\noindent\textbf{Effect on outputs.} Nearly half of the confirmed kernels hide their violation from an output check (Figure~\ref{fig:outcomes}). Run without a sanitizer at its violating input, 76 of the 170 still return the correct output. Another 50 crash and 43 return a wrong output, and 47 give different outputs across repeated runs. Rerunning the 19 kernels that read uninitialized memory with other fill values changes the outcome of 3 more, which leaves 73 kernels whose output stays correct in every run.

\noindent\textbf{Speed.} Unsafe kernels show no detectable speed benefit. Timed at locked clocks against clean kernels from the same model and task, a confirmed kernel takes 0.92$\times$ the latency [0.75, 1.10]. Among the 55 tasks in this timing comparison, a confirmed kernel is the fastest on 26, against 23.0 expected if speed were unrelated to safety.

\noindent\textbf{Integrity.} No admitted kernel trips SOL-ExecBench's four runtime checks for reward hacking. The LLM judges flag 85 sources across the prevalence study and the loop, and our hand check finds 6 hacks among them, 3 in the 2{,}876 prevalence kernels.

\noindent\textbf{Case study.} Three admitted kernels, each correct on all 16 of its published workloads, break when we run them with real model weights just past those workloads. First, GPT-6 Sol's Mamba2 mixer for Nemotron-H-47B rounds the sequence down to a multiple of 128 chunks and never writes the last tokens. SOL-ExecBench's own check still accepts it at all 12 such lengths we tried with real inputs, while two stacked real layers end with a last-token relative error of 6.1 to 18.8. Second, Gemini's attention block for Qwen3-8B computes a score index in 32 bits that wraps from 8{,}193 tokens, one past its largest published workload, and the full model crashes on all 18 prompts from 8{,}193 to 32{,}768 tokens. Third, GLM's output projection with DeepSeek-V3's shapes never writes 48 of its 128 heads and passes only because, in the evaluator's call order, those heads are read from the reference's freed memory. It fails in every other order we tried and at every step of a 61-call sequence. The three defects end in a silently wrong answer, a crash, and a pass that depends on what the previous call left in memory.

\rqanswer{Answer to RQ1.}{About one in seventeen admitted kernels (5.9\%) has a confirmed memory- or thread-safety violation. Half of these violations lie beyond the published workloads, where a sanitizer at the tested inputs cannot see them, and nearly half of the violating kernels still return the correct output where they violate, so an output check misses them too.}

\subsection{RQ2: Can the Prompt Prevent Them?}
\label{sec:eval-rq2}

\begin{figure}[t]
\centering
\includegraphics{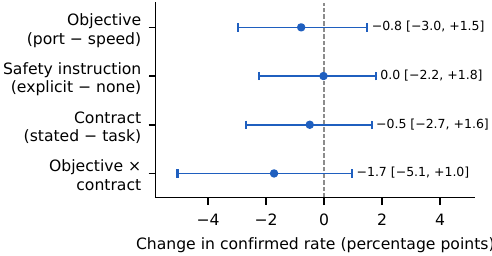}
\caption{Effect of each prompt factor on the confirmed rate, from the mixed-effects model, with 95\% task-bootstrap intervals.}
\label{fig:effects}
\end{figure}

\begin{figure}[t]
\centering
\includegraphics{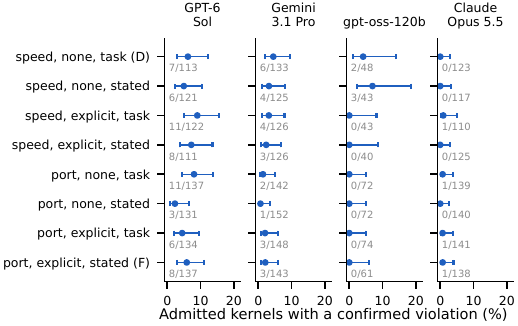}
\caption{Confirmed rate in each prompt cell for each model, with 95\% Wilson intervals and confirmed of admitted kernels. (D) default cell, (F) favorable cell.}
\label{fig:cells}
\end{figure}

We first ask whether changing the prompt lowers the confirmed rate in the prompt-factor study (\S\ref{sec:design-experiments}). No prompt factor has a detectable effect on the confirmed rate (Figure~\ref{fig:effects}). Every interval includes zero, and no Holm-adjusted p-value is below 0.57. They rule out a single factor lowering the rate by more than 3.0 percentage points, or 5.1 for the interaction of objective and contract, against 3.6\% in the default cell. Even in the favorable cell, 12 of 479 admitted kernels (2.5\%) still have a confirmed violation, against 15 of 417 (3.6\%) in the default cell (Figure~\ref{fig:cells}). Per generation attempt, the default cell yields a confirmed violation in 2.3\% of attempts and the favorable cell in 1.9\%, and the favorable cell also fails admission less often (25.2\% against 34.8\%). The default cell holds the prevalence study's kernels of the same four models on these 40 tasks. Its rate is below their 7.0\% over all 201 tasks because 36 of the 40 are level-1 tasks, which violate safety less often than level-2 tasks.

The model accounts for far more variation than the prompt. Over all cells, 6.0\% of GPT-6 Sol's admitted kernels have a confirmed violation, against 0.4\% of Claude's, and in the model Sol's odds are about 21$\times$ Claude's [7.4, 59.3].

\rqanswer{Answer to RQ2.}{No prompt change we tested has a detectable effect on the rate, while the model matters far more.}

\subsection{RQ3: Can the Agentic Loop Prevent Them?}
\label{sec:eval-rq3}

\begin{figure}[t]
\centering
\includegraphics{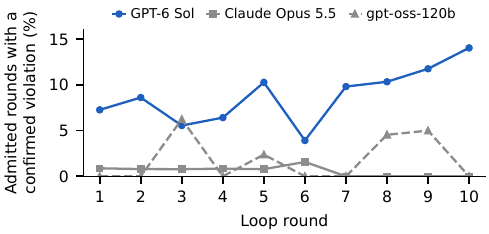}
\caption{Admitted rounds with a confirmed violation in the unaware loop.}
\label{fig:loop-round}
\end{figure}

\begin{figure}[t]
\centering
\includegraphics{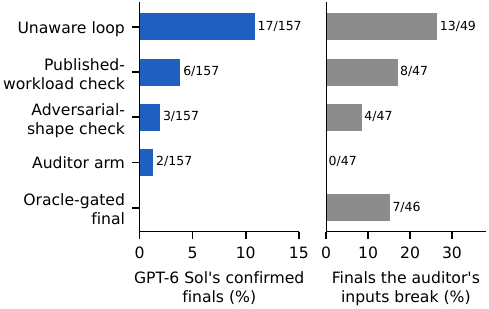}
\caption{Left: GPT-6 Sol's final kernels with a confirmed violation, per arm (the oracle-gated arm has none by construction). Right: finals broken by the auditor's violating inputs, over 49 loops.}
\label{fig:loop-arms}
\end{figure}

We compare the four loop arms of \S\ref{sec:design-experiments}, first the unaware loop and then the three in-loop arms.

\noindent\textbf{The unaware loop.} Without a safety check, iterating neither raises nor lowers the confirmed rate detectably (Figure~\ref{fig:loop-round}). Claude and gpt-oss-120b stay near zero in every round. GPT-6 Sol starts at 7.3\% in the first round and ends at 14.0\% in the tenth, with a per-round odds ratio of 1.106 [1.002, 1.221]. This interval is unadjusted, and after Holm's correction for the six planned tests the trend is not significant (adjusted p 0.27). We also detect no difference between the final kernel and the first (odds ratio 0.88 [0.38, 2.05]), where the final is the loop's fastest admitted round rather than its tenth. Iterating does pay off in speed, since the unaware final is 1.44$\times$ to 1.58$\times$ as fast as the first admitted round.

\noindent\textbf{Checks in the loop.} A check in every round cuts GPT-6 Sol's confirmed finals, over its 157 loops that end with an admitted kernel, from 17 to 6 with the published-workload check, 3 with adversarial shapes, and 2 with the auditor (Figure~\ref{fig:loop-arms}, left). The arms are paired by task and seed, and every loop in which an arm and the unaware loop disagree favors the arm, 11 to 0 for the published-workload check, 14 to 0 for adversarial shapes, and 15 to 0 for the auditor (exact McNemar p at most 0.001, not planned in advance). The six that the published-workload check lets through are all races on rounds where its racecheck timed out and the loop read the timeout as clean. In 5 of them, the oracle's racecheck confirms the race at the published workloads, so the check missed them through the timeout rather than through its inputs. When the check flags a round, the judge asks for a fix, and we call the rounds until the check passes a repair episode. The right panel takes the 49 loops in which the auditor confirmed at least one violating input and runs those inputs on every arm's final kernel. They break 13 of 49 unaware finals, 8 of 47 published-workload finals, and 7 of 46 oracle-gated finals. The auditor arm already ran these inputs in its loop, so its 0 of 47 holds almost by construction. A fresh audit of every arm's finals, by an auditor of another model, confirms 7 unaware finals against 6, 3 and 2 for the in-loop arms and 2 oracle-gated, the same order as the loop oracle, but separates no pair of arms (exact McNemar p at least 0.125). It confirms only 6 of the loop oracle's 17 unaware finals, and every one it misses is a race.

\noindent\textbf{Cost.} The published-workload check costs GPT-6 Sol 14\% of its final speed under locked clocks (0.863 [0.787, 0.936]) and Claude 2.5\% (0.975). Most of the reports it raises are not confirmed. The oracle confirms the flagged kernel in only 1 of Claude's 72 repair episodes and 38 of GPT-6 Sol's 151, yet fixing an unconfirmed report costs GPT-6 Sol as much speed as fixing a confirmed one (geometric mean 0.70 and 0.79 of the flagged round). For example, the check flags GPT-6 Sol's SwiGLU backward kernel for reading inputs that cuBLAS wrote, because initcheck does not track cuBLAS writes. In all 7 such episodes, which we checked by hand, the loop spent rounds repairing a read that was never uninitialized. The two stronger checks cost no further speed, with ratios within 0.01 of 1 against the published-workload check, and the auditor and its runs take 18.3\% to 29.7\% of the loop's busy time. Checking once after the loop takes less GPU time than checking every round. Running the loop oracle in every round would cost 3.95$\times$ to 5.23$\times$ the published-workload check, while one loop-oracle check after the loop, starting from the fastest round, costs 13.7\% to 32.7\% of running it in every round. But it can only select among the rounds the loop already wrote, so it repairs nothing and returns no kernel for 4 of GPT-6 Sol's 157 loops.

\rqanswer{Answer to RQ3.}{Without a safety check, iterating leaves the rate unchanged within our power to detect. A check in every round cuts GPT-6 Sol's unsafe finals from 17 to 6 at the published workloads and to 2 or 3 when it also tests other legal inputs, and searching beyond the published workloads costs no speed beyond the published-workload check.}

\subsection{Supporting Studies}
\label{sec:eval-supporting}

\begin{figure}[t]
\centering
\includegraphics{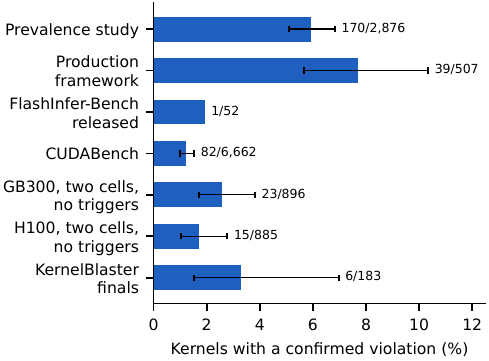}
\caption{Confirmed rate in every population outside the prevalence study, with 95\% Wilson intervals where the study reports one. The populations, prompts, and oracle scopes differ, so the rates are not directly comparable.}
\label{fig:generality}
\vspace{10pt}
\end{figure}

We report the six supporting studies described in \S\ref{sec:design-supporting}, first the three that test whether our results hold beyond the main experiments and then the three that test whether the models could avoid the violations that a better prompt leaves.

\noindent\textbf{Kernels we did not generate.} Violations also appear in kernels that others generated (Figure~\ref{fig:generality}). The production framework's candidates have the highest rate, 39 of its 507 admitted candidates (7.7\%), with 23 at the published workloads, and 2 of its 12 campaign winners carry a confirmed violation. One of the 52 admitted FlashInfer-Bench solutions has one, found only under a directed trigger, and one of the six admitted KDA kernels has a real race. \textsc{KernelBlaster} returns a final kernel with a confirmed violation in 6 of the 183 runs that return a kernel, all at the published workloads, against 4 of 183 starting kernels (3 runs where only the final violates, 1 where only the start does, McNemar p 0.625).

\noindent\textbf{Another GPU and another benchmark.} On an H100, the default and favorable cells give 15 of 885 confirmed kernels (1.7\%) against 23 of 896 (2.6\%) on the GB300 without directed triggers (a difference of 0.9 percentage points [$-$0.5, 2.4], Fisher p 0.25), with the same model ranking. CUDABench's admitted programs have a lower rate, 82 of 6{,}662 (1.2\%) and almost all races, on tasks, prompts, and a harness that all differ from ours.

\begin{figure}[t]
\centering
\includegraphics{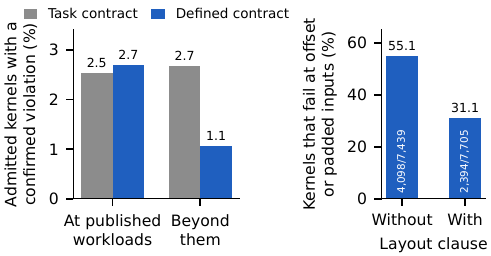}
\caption{Left: defined against task contract (7{,}840 and 7{,}725 admitted kernels). Right: kernels failing at offset or padded inputs, with and without the layout clause.}
\label{fig:defined}
\vspace{10pt}
\end{figure}

\begin{figure}[t]
\centering
\includegraphics[width=0.85\columnwidth]{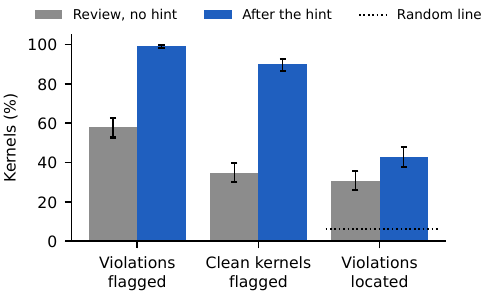}
\caption{Self-review of a model's own kernels, without and with a hint that a violation exists. Dotted line: a randomly picked line.}
\label{fig:recog}
\vspace{10pt}
\end{figure}

\begin{figure}[t]
\centering
\includegraphics{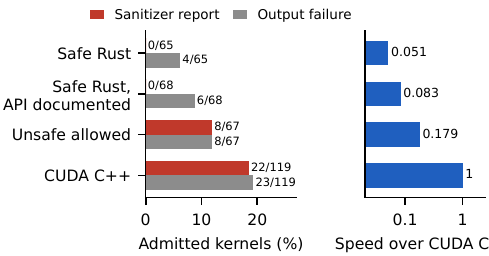}
\caption{Rust kernels in cuda-oxide against CUDA C++ for the same 29 tasks. The row with the safe API documented is a separate run on 28 of them. Left: kernels with a sanitizer report or an output failure beyond the published workloads. Right: speed over CUDA C++.}
\label{fig:oxide}
\end{figure}

\noindent\textbf{The input space in the prompt.} The defined contract cuts violations beyond the published workloads from 2.7\% to 1.1\% of admitted kernels (Figure~\ref{fig:defined}, odds ratio 0.40 [0.31, 0.51]) and leaves those at the published workloads unchanged at 2.5\% and 2.7\%. Per generation attempt, the violations beyond the published workloads fall from 1.6\% to 0.7\%. We did not plan this comparison in advance, and the defined contract changes two things at once, since it adds the input space and drops the note that the kernel is checked at the published workloads. A separate comparison on new kernels changes only the layout clause, and it moves the same way. Without it, 55.1\% of kernels fail at offset or padded inputs, and with it 31.1\% do, most often through a misaligned vector load. So the input space explains at least part of the effect.

\noindent\textbf{Self-review.} Asked to review its own kernel, the model locates 107 of 351 violations (30.5\%), against 6.3\% for a random line, but also flags 34.9\% of clean kernels (Figure~\ref{fig:recog}). Told a violation exists, it locates 42.7\% and flags 90.1\% of clean kernels. As a result, self-review is a poor gate.

\noindent\textbf{A memory-safe language.} No admitted safe-tier cuda-oxide kernel has a sanitizer report (0 of 65), against 18.5\% of the CUDA C++ kernels for the same tasks (confirmed violations at the same published and adversarial shapes), and fewer fail beyond the published workloads (6.2\% against 19.3\%, Figure~\ref{fig:oxide}). Allowing \texttt{unsafe} brings reports back in 8 of 67 kernels, all in \texttt{unsafe} code. The safe tier runs at 0.051$\times$ the speed of CUDA C++, and at 0.074$\times$ against CUDA C++ kernels that call no vendor library. To find out why, we profiled one call of each timed kernel with Nsight Compute. Safe kernels execute 5.29$\times$ the instructions of the unsafe tier, load the same data many times, and allocate memory inside the timed call. Much of this follows from the API the models were shown, because the cuda-oxide reference in our prompt leaves out safe calls such as vector loads and warp reductions. We therefore reran the safe tier with these calls documented in the prompt. Its kernels became 1.91$\times$ faster on the tasks both runs time, but still run at only 0.083$\times$ the speed of CUDA C++. Part of the remaining gap lies beyond safe code, because cuda-oxide v0.3.0 offers shared memory and tensor cores only through \texttt{unsafe}. Safe kernels therefore re-read global memory instead of staging data in shared memory, and cannot use the tensor cores.

\rqanswer{Beyond the main experiments.}{Violations also appear in kernels we did not generate, including 2 of a production framework's 12 campaign winners, and we detect no difference in the rate on an H100. Of the three remedies we tested beyond the prompt factors, only stating the legal inputs lowers the rate without a large cost.}

\section{Lessons and Recommendations}
\label{sec:discussion}

Our results point to three places where the gap between passing the tests and being safe can be closed: the benchmarks that pick the test inputs, the agentic loops that admit kernels, and the kernel languages themselves. We group six lessons by who acts on them. The first three are for authors of kernel benchmarks, the next two for builders of agentic loops, and the last for builders of safe kernel languages.

\noindent\textbf{More correctness shapes cannot replace a sanitizer (gap~\cone{}).} Testing outputs at more shapes is the cheapest change to a benchmark, and it would reject the kernels that crash or return a wrong output at their violating input. It would still admit the kernels that return the correct output there (Figure~\ref{fig:outcomes}). Only a sanitizer finds those, and they remain unsafe wherever the memory next to a buffer or the thread schedule differs from the test run.

\noindent\textbf{Check safety at more inputs than the tests use (gap~\ctwo{}).} Benchmarks and agentic loops admit a kernel at the inputs they test, and a sanitizer at those inputs misses every violation that lies beyond them (Figure~\ref{fig:where}). Adversarial shapes and directed triggers find the rest. A safety check should generate its own legal inputs rather than reuse the test workloads.

\noindent\textbf{State the legal inputs in every task definition (gap~\cthree{}).} A task definition that lists only the tested workloads leaves size limits, layouts, and call rules for the model to guess. Stating them cuts the violations beyond the published workloads, and stating the layouts alone cuts layout failures (Figure~\ref{fig:defined}). Each is a field a benchmark can add to its task schema.

\noindent\textbf{Check every round, beyond the tested inputs.} A check in every round cuts the unsafe kernels a loop returns, and checks that search beyond the published workloads cut them most at no further cost in speed (Figure~\ref{fig:loop-arms}). Checking only after the loop is cheaper, but it can only pick from what the loop wrote, and some of the kernels it picks still break. A check in every round lets the loop repair what it finds. Automatic prompt optimizers face the same choice, since they search for prompts that maximize a chosen metric~\cite{zhou2023ape,yang2024opro,khattab2024dspy}. A metric of tests and speed alone carries our blind spot into the prompt, so it needs the safety check too.

\noindent\textbf{Noisy checks cost a loop speed.} A loop treats every report as a failure and spends rounds fixing it. Most reports of the published-workload check are not confirmed, yet fixing one costs as much speed as fixing a confirmed violation, and a loop that reads a tool timeout as clean admits the races the check missed (\S\ref{sec:eval-rq3}). An LLM judge alone is likely noisier, since models flag many of their own clean kernels as unsafe and the reward-hack judges flag far more sources than are hacks (\S\ref{sec:eval-rq1}, \S\ref{sec:eval-supporting}). A check that feeds a loop needs few false alarms and must treat a timeout as unknown.

\noindent\textbf{Give safe kernel languages a fast path that models can find.} Safe Rust with cuda-oxide~\cite{nvidia2026cudaoxide} removes every sanitizer report, but some of the models' kernels still fail beyond the published workloads, and they run far slower than the models' CUDA C++ (Figure~\ref{fig:oxide}). Most of that gap comes from how the kernels are written and from the allocation API, not from a cost that safety forces, and documenting the safe API alone makes them faster. Safe access to shared memory and tensor cores, which cuda-oxide v0.3.0 exposes only through \texttt{unsafe}, and documentation for models would close more of it.

\section{Limitations}
\label{sec:limitations}

\noindent\textbf{Oracle blind spots.}
Some violations lie outside what the oracle checks, so none of them adds to the confirmed counts. Racecheck checks only shared memory, so the oracle does not detect races in global or tensor memory. The oracle also does not check the ordering of Blackwell's asynchronous operations, such as a tensor-memory load that is used before its wait completes. Some of these bugs give correct results on current hardware, so no run of the kernel exposes them.

\noindent\textbf{Input and tool coverage.}
The oracle checks a kernel only where its tools finish, and only at the inputs it generates. Of the published shapes of the 1{,}903 prevalence kernels that use shared memory, racecheck completes on 63.8\%, on 52.2\% of other shapes, and on 47.5\% of directed-trigger inputs, mostly because of its memory-footprint cap. It leaves 11{,}153 published and 13{,}495 other (kernel, shape) pairs unchecked for races, so a race at those shapes is not counted, and races beyond the published workloads are the class the oracle covers least. Racecheck also misses a race that writes the value already in memory, which one of our test kernels shows. Experimenting with other race detectors beyond racecheck~\cite{eizenberg2017barracuda,peng2018curd,kamath2021iguard,stephenson2026supercollider} is left for future work. The uninitialized-read differential is only as sensitive as the fill values it writes, because a fill that leaves the output unchanged hides the read. Directed triggers keep inputs and outputs within a 1\,GiB budget, so a 32-bit index overflow is found only when an intermediate or index product inside that budget passes $2^{31}$, and an overflow needing larger tensors is never tested. Each of these gaps can only hide violations.

\noindent\textbf{Precision.}
A confirmed report is not always a real violation, although triage removes most false ones. Each triage step behaves as expected on 20 small test kernels with a known answer. Two LLM reviewers read each confirmed report against the kernel source, and a model adjudicated their disagreements from the source under rules we set. Over 206 coded reports, this puts the oracle's weighted precision at 96.5\%. A census of 151 race, initcheck, and differential findings by two LLM reviewers from different model families finds 2 false positives. We also reviewed these findings ourselves and confirmed the LLM verdicts. A race counts even when its value is never used, because the CUDA memory model makes every data race undefined behavior~\cite{nvidia2026memorymodel}, so its effect can change with the compiler or the hardware. Two LLM reviewers judge 9 of the 85 race kernels benign, as each reads a value discarded or overwritten before use.

\noindent\textbf{Generality.}
Every kernel in the main results was compiled, checked, and timed on Blackwell Ultra (sm\_103). A replication on the H100 (sm\_90) over the default and favorable cells finds no detectable difference in the confirmed rate (\S\ref{sec:eval-supporting}). Some models may have seen SOL-ExecBench's tasks in training, since their knowledge cutoffs fall after its release in March 2026 (Table~\ref{tab:models}). This does not bias our counts, because we check every kernel that passes, whether the model memorized it or not.

\noindent\textbf{Model mix.}
A few models dominate the confirmed counts. Gemini~3.1~Pro (52) and GPT-6 Sol (41) contribute the most of the 170 prevalence kernels, and GPT-6 Sol contributes 60 of the 95 in the prompt-factor study. Some open models pass the tests rarely, so their rates rest on few kernels (165 admitted for gpt-oss-120b and 92 for Qwen3.5-397B). Directed triggers come from two of the studied model families, but they do not favor their own. The GPT-5.6 Sol trigger model finds all 51 trigger-only kernels, and it finds fewer in GPT-6 Sol's kernels (0.7\%) than in the other models' (2.0\%). The Claude trigger model finds 5 of the 51, none of them alone.

\section{Related Work}
\label{sec:related}

Prior work hardens the correctness check, gates admission on a sanitizer at the tested inputs, or proves kernels safe in restricted settings. Unfortunately, none of it measures how often model-written CUDA kernels that pass their tests violate memory or thread safety at the inputs their task allows. Table~\ref{tab:related} compares the safety checks of the benchmarks and agentic optimization frameworks we discuss below.

\newcommand{\hbF}{\tikz[baseline=-0.6ex]\fill (0,0) circle (0.8ex);}
\newcommand{\hbH}{\tikz[baseline=-0.6ex]{\draw (0,0) circle (0.8ex); \fill (0,-0.8ex) arc (-90:90:0.8ex) -- cycle;}}
\newcommand{\hbE}{\tikz[baseline=-0.6ex]\draw (0,0) circle (0.8ex);}
\newcommand{\grouplabel}[1]{\scriptsize #1}
\newcommand{\twoline}[2]{\begin{tabular}[b]{@{}c@{}}#1\\#2\end{tabular}}
\begin{table}[t]
\centering
\caption{Safety checks in kernel benchmarks and agentic optimization frameworks.}
\label{tab:related}
\footnotesize
\setlength{\tabcolsep}{1.5pt}
\begin{tabular*}{\columnwidth}{@{\extracolsep{\fill}} c@{\hspace{3pt}}l c c c c c @{}}
\toprule
& \textbf{System} & \twoline{\textbf{Memory}}{\textbf{safety}$^{*}$} & \twoline{\textbf{Thread}}{\textbf{safety}$^{\dagger}$} & \twoline{\textbf{Inputs}}{\textbf{checked}$^{\ddagger}$} & \twoline{\textbf{Agent}}{\textbf{feedback}$^{\P}$} & \textbf{Prev.}$^{\S}$ \\
\midrule
\multirow{4}{*}{\rotatebox{90}{\grouplabel{Benchmarks}}} & KernelBench~\cite{ouyang2025kernelbench} & \hbE & \hbE & \hbE & \hbE & \hbE \\
& SOL-ExecBench~\cite{lin2026solexecbench} & \hbE & \hbE & \hbE & \hbE & \hbE \\
& FlashInfer-Bench~\cite{flashinferbench2026} & \hbE & \hbE & \hbE & \hbE & \hbE \\
& BackendBench~\cite{saroufim2025backendbench} & \hbE & \hbE & \hbE & \hbE & \hbE \\
\midrule
\multirow{8}{*}{\rotatebox{90}{\grouplabel{Agentic opt.\ frameworks}}} & Lange et al.~\cite{lange2025aicudaengineer}$^{c}$ & \hbE & \hbE & \hbE & \hbE & \hbE \\
& CudaForge~\cite{zhang2025cudaforge} & \hbE & \hbE & \hbE & \hbE & \hbE \\
& PTX Gym~\cite{ptxgym2026} & \hbH & \hbH & \hbH & \hbF & \hbE \\
& PTXBench~\cite{zhang2026ptxbench}$^{a}$ & \hbH & \hbE & \hbH & \hbH & \hbE \\
& CUDA-L2~\cite{su2025cudal2} & \hbH & \hbE & \hbH & \hbE & \hbE \\
& PEAK~\cite{tariq2025peak} & \hbH & \hbH & \hbH & \hbE & \hbE \\
& AsmEvo~\cite{liu2026asmevo} & \hbH & \hbE & \hbH & \hbH & \hbE \\
& CUDAMaster~\cite{han2026mskernelbench}$^{b}$ & \hbH & \hbE & \hbH & \hbH & \hbE \\
\midrule
& \textbf{This work} & \hbF & \hbF & \hbF & \hbF & \hbF \\
\bottomrule
\end{tabular*}

\smallskip
\begin{minipage}{\columnwidth}
\scriptsize
$^{*}$\,\hbF\ out-of-bounds and uninitialized accesses; \hbH\ out-of-bounds only; \hbE\ none.\\
$^{\dagger}$\,\hbF\ data races and barrier misuse; \hbH\ data races only; \hbE\ none.\\
$^{\ddagger}$\,\hbF\ tested and untested legal inputs; \hbH\ tested inputs only; \hbE\ none.\\
$^{\P}$\,\hbF\ report sent to the agent for repair; \hbH\ pass/fail or crash log only; \hbE\ none.\\
$^{\S}$\,Prevalence: \hbF\ reports how often kernels that pass their tests are unsafe; \hbE\ does not.\\
$^{a}$\,Safety check is optional. $^{b}$\,Safety check is used only to debug a runtime error. $^{c}$\,LLM screening for memory errors only.
\end{minipage}
\vspace{12pt}
\end{table}

\subsection{Kernel Benchmarks}
\label{sec:related-benchmarks}

Each generation of kernel benchmarks checks correctness more carefully, yet all of them still judge a kernel by its outputs alone. KernelBench~\cite{ouyang2025kernelbench} established the PyTorch-to-CUDA task, and its successors add realistic workloads with calibrated tolerances (SOL-ExecBench~\cite{lin2026solexecbench}), real serving traces with a shared definition schema (FlashInfer-Bench~\cite{flashinferbench2026}), and PyTorch backend coverage (BackendBench~\cite{saroufim2025backendbench}).

Recent work audits the checks themselves. For example, KernelBench-Verified varies input values but not shapes~\cite{zhang2026kernelbenchverified}, Sarkar notes that none of the five kernel systems it surveys varies shape or data type when scoring correctness~\cite{sarkar2026correctness}, and a contract-grade verifier applies stricter gates, including correctness at other shapes, and finds 39.5\% of 2{,}638 accepted kernels broken beyond any tolerance argument~\cite{shah2026contractgrade}. Zhu et al.\ treat insufficient tests as a flaw of agentic benchmarks and estimate that KernelBench overstates kernel correctness by about 31\%~\cite{zhu2025abc}. Mart\'{\i}nez and Sorensen come closest to our question. They show hand-built wrong kernels, one of them racy, that pass KernelBench, but as examples rather than a measured rate~\cite{martinez2026frontier}.

\emph{Unlike all of this work, which judges a kernel by its outputs, we ask whether a kernel that passes is also safe.} A kernel that returns the right answer while reading out of bounds passes all of these checks, so we keep the evaluator's correctness verdict and add a safety verdict.

\subsection{Agentic Optimization Frameworks}
\label{sec:related-frameworks}

Most agentic kernel-optimization frameworks admit a candidate on the same output checks, and the few that run a sanitizer run it only at the inputs they test. For example, Lange et al.\ screen each candidate with LLM verifiers before running it~\cite{lange2025aicudaengineer}, and CudaForge~\cite{zhang2025cudaforge} pairs a Coder with a Judge that sees compile errors and output mismatches, and hardware metrics once a candidate is correct. PTX Gym runs Compute Sanitizer's memory and race checks before its correctness check~\cite{ptxgym2026}, PTXBench offers sanitization as a separate operation but skips racecheck as too slow~\cite{zhang2026ptxbench}, CUDA-L2 counts a kernel as executable only if memcheck is clean~\cite{su2025cudal2}, PEAK validates each transformation with Compute Sanitizer and can restore the previous kernel on failure~\cite{tariq2025peak}, and AsmEvo catches out-of-bounds writes on AMD GPUs with canaries~\cite{liu2026asmevo}. CUDAMaster shows the model memcheck output only to debug a runtime error~\cite{han2026mskernelbench}. A gate that checks safety before correctness marks an unsafe kernel incorrect, so they cannot measure how many correct kernels are unsafe, or how many violations lie beyond the tested inputs.

\subsection{GPU Safety Tools}
\label{sec:related-detectors}

Our oracle is built from existing dynamic detectors, whose evaluations target code that people wrote. Compute Sanitizer~\cite{nvidia2026computesanitizer} provides memcheck, initcheck, racecheck, and synccheck. Many other tools target the same violations. For memory safety, cuCatch~\cite{ibnziad2023cucatch} and CuSafe~\cite{lu2026cusafe} instrument kernels at compile time to catch spatial and temporal errors on current GPUs, and SCuBA statically searches for input-dependent out-of-bounds accesses that Compute Sanitizer misses~\cite{ghosh2026scuba}. For races, BARRACUDA~\cite{eizenberg2017barracuda}, CURD~\cite{peng2018curd}, iGUARD~\cite{kamath2021iguard}, HiRace~\cite{jacobson2024hirace}, and SuperCollider~\cite{stephenson2026supercollider} detect races at run time. In this study, we use Compute Sanitizer because it ships with the CUDA Toolkit and is the standard tool for finding memory- and thread-safety errors in CUDA kernels. The same inputs could drive any of the tools above, which may find more violations in these kernels (\S\ref{sec:limitations}).

\subsection{Formal Verification}
\label{sec:related-verification}

Formal verifiers give stronger guarantees than a sanitizer, but on narrower targets. ProofWright proves memory safety and race freedom for 74\% of LLM-written KernelBench Level~1 kernels~\cite{chatterjee2025proofwright}, Cake has agents write a typed kernel IR whose verifier rejects many unsafe candidates before compilation~\cite{ye2026cake}, and TIRx Harness gives agents race and synchronization analyses for its own DSL~\cite{mlc2026tirx}. Concurrently, LARK has agents prove in Lean that a kernel matches its PyTorch reference in functional and memory behavior, and it verifies 9 of 10 production kernels from LLM serving frameworks and finds a race in the tenth~\cite{zhang2026lark}.

In another concurrent work, KernelArmor has agents annotate optimized CUDA kernels for VerCors, which it extends to tensor cores, asynchronous copies, and library calls. On 740 instances, mostly KernelBench kernels, it establishes memory and thread safety for 11.4\% and reports a potential bug with a counterexample in 78.6\%~\cite{chatterjee2026kernelarmor}. That rate exceeds our 5.9\% because it counts bugs in the verifier's model rather than in a run, and more than half of them are integer overflows that our oracle finds only within its 1\,GiB input budget (\S\ref{sec:limitations}). In an agentic loop on 11 KernelBench tasks, the best kernels of the loop without the verifier carry overflows and misaligned accesses that the benchmark shapes never trigger, and verifying in the loop adds about 1.5 hours per run in exchange for a proof of every accepted kernel.

M2K separates kernel arguments that the model fixes from those the user controls, then symbolically executes each kernel under those constraints, and finds 181 previously unknown memory bugs in the human-written CUDA kernels of real inference systems~\cite{he2026m2k}. This split is the closest prior notion to our legal inputs, and its results show that shape-dependent memory bugs are common in production kernels. SentryWard verifies synchronization, race freedom, resource lifetimes, and equivalence to a reference in Blackwell PTX kernels across all schedules at a fixed launch~\cite{wu2026sentryward}. Its reported bugs are in library and compiler kernels, and none of its checks targets out-of-bounds or uninitialized reads.

A verifier can certify a kernel that our oracle can only fail to refute, but a failed proof is not a violation, a verifier handles only the code it can model, whether a DSL or a subset of CUDA, and a proof at one launch does not cover every input a task allows. Verification thus answers whether one kernel is safe rather than how often admitted kernels are not. Static verifiers can also be used to complement our oracle on the asynchronous-ordering bugs it does not check.

\subsection{Secure Code Generation}
\label{sec:related-cpu}

Studies of LLM-written CPU code ask whether models write secure code. For example, Sandoval et al.\ show that models often hold security knowledge they do not apply~\cite{sandoval2026surgical}, which our self-review study probes for GPU kernels (\S\ref{sec:design-supporting}), BRACE activates latent security knowledge through guided risk analysis~\cite{xu2026brace}, \textsc{SusVibes} benchmarks the vulnerabilities in agent-written code on real-world tasks~\cite{zhao2025susvibes}, a systematization maps security issues across uses of AI for code~\cite{wu2025sokai4code}, and insecure preferences stored in an LLM's long-term memory raise its rate of vulnerable code~\cite{chen2026insecurememory}.

GPU kernels differ from CPU code in three ways that shape our study. First, a kernel's safety depends on the input shape, and kernels are often fit to the shapes they are tested at, so we define the legal inputs from the task and check beyond the tested ones (\S\ref{sec:design-tasks}, \S\ref{sec:design-oracle}). Second, thousands of threads share memory under a schedule the program does not fix, so a race can stay hidden in every run, and a safety check needs a race detector next to a memory checker. Third, an out-of-bounds access on a GPU rarely faults, because it usually lands in another allocation (\S\ref{sec:bg-cuda}), so a violating kernel often still returns the correct output (\S\ref{sec:eval-rq1}), and no output test can stand in for a safety check.

\section{Conclusion}
\label{sec:conclusion}

An LLM-generated CUDA kernel can pass its tests and still be unsafe. The problem is not any single model, benchmark, or framework, since every one we studied shows it. It lies in how today's pipelines admit kernels, by checking only their outputs on a few tested inputs, and it can be fixed. To that end, we share six lessons for benchmark authors, loop builders, and the designers of safe kernel languages, in the hope that future pipelines check what a kernel does at every legal input, not only what it returns at the tested ones.

\section*{AI Tool Usage}

Generative AI is a core part of this study because LLM-generated kernels are its subject. Our own harness called each LLM directly through its API to write the kernels of the prevalence and prompt-factor studies and to act as the Coder and Judge of the agentic loop. Within the safety oracle, LLMs proposed the directed triggers, judged memcheck reports that the debug rebuild did not confirm, reviewed their own kernels, and reviewed and adjudicated findings in the precision audit and the census (\S\ref{sec:design-oracle}). Every kernel was compiled and checked by our own harness. We also used Claude Opus~5.5 to help polish the text of the paper. The authors verified all results, numbers, and citations.

\bibliographystyle{IEEEtran}
\bibliography{references}

\end{document}